\documentclass[10pt,final,twocolumn]{IEEEtran}

\usepackage{amsmath,amssymb,mathtools}
\usepackage{bm}
\usepackage{siunitx}
\usepackage{graphicx}
\usepackage{booktabs}
\usepackage{algorithm}
\usepackage{algorithmic}
\usepackage{hyperref}
\usepackage{enumitem}
\usepackage{makecell}
\usepackage[caption=false,font=footnotesize]{subfig}

\usepackage[noadjust]{cite}

\allowdisplaybreaks

\newcommand{\E}{\mathbb{E}}

\newcommand{\SINR}{\mathrm{SINR}}
\newcommand{\UL}{\mathrm{UL}}
\newcommand{\DL}{\mathrm{DL}}

\newcommand{\argmax}{\mathop{\mathrm{arg\,max}}}

\newtheorem{theorem}{Theorem}
\newtheorem{proposition}{Proposition}
\newtheorem{corollary}{Corollary}
\newtheorem{lemma}{Lemma}
\newtheorem{remark}{Remark}

\title{\LARGE Distributed Multi-User Spectrum Allocation in NOMA Networks: \\A CSMA-Based Auction Approach}

\author{Alon Feldinger, Kobi Cohen
    \thanks{Alon Feldinger and Kobi Cohen are with the School of Electrical and Computer Engineering, Ben-Gurion University of the Negev, Beer Sheva 8410501 Israel. Email: alonfel@post.bgu.ac.il, yakovsec@bgu.ac.il.}
    \thanks{This work has been submitted to the IEEE for possible publication.
Copyright may be transferred without notice, after which this version may
no longer be accessible.}
}

\begin{document}
\maketitle

\begin{abstract}
We study distributed multi-user spectrum allocation in large-scale wireless networks employing non-orthogonal multiple access (NOMA).
Unlike conventional spectrum allocation under orthogonal multiple access (OMA), in NOMA networks the achievable rates depend not only on individual channel conditions but also on the composition of users sharing spectral resources and their successive interference cancellation (SIC) decoding orders.
This interdependence complicates spectrum allocation, particularly when jointly accounting for uplink and downlink communications.

To address this challenge, we develop a novel matching-based optimization framework that captures decoding-dependent utilities using locally available channel statistics.
The resulting approximation admits an efficient centralized solution.
Building on this formulation, we develop a distributed carrier sense multiple access (CSMA)-based NOMA auction (DCNA) algorithm that enables spectrum allocation through local computations and limited control signaling, without requiring centralized coordination or global channel information.

We establish rate approximation bounds and show that, under the stated auction conditions, DCNA converges in finite time with probability one to a solution whose optimality gap relative to the centralized matching solution can be made arbitrarily small.
Furthermore, we establish performance bounds relative to the original optimization problem, accounting for both the matching approximation and the distributed auction.
Numerical results demonstrate near-optimal performance in small-scale networks, while in large-scale networks, DCNA achieves essentially the same performance as its centralized counterpart and significantly outperforms the considered baseline methods.
\end{abstract}

\begin{IEEEkeywords}
Non-orthogonal multiple access (NOMA), spectrum allocation, distributed optimization, CSMA-based auctions, maximum-weight matching.
\end{IEEEkeywords}

\section{Introduction}\label{sec:intro}

The increasing demand for wireless connectivity poses significant challenges to the efficient utilization of limited spectral resources in current and next-generation wireless networks \cite{ITU_M2083,ITU_M2160,Andrews_JSAC_2014,Dai_COMST_2018}.
While conventional orthogonal multiple access (OMA) techniques avoid interference among users by allocating orthogonal resources, they limit the number of users that can be simultaneously served \cite{Dai_ComMag_2015,naparstek2018deep}.
Power-domain non-orthogonal multiple access (PD-NOMA) improves spectral efficiency by allowing multiple users to share the same spectral resources through power-domain multiplexing and successive interference cancellation (SIC) \cite{Dai_COMST_2018,Ding_ComMag_2017,Islam_COMST_2017,Liu2017ProcIEEE}, making it a promising technology for next-generation wireless networks \cite{9693417,Ahmed2024COMSTJourneyNGMA}.

Despite its advantages, practical considerations such as SIC complexity and error propagation typically limit the number of users that can be multiplexed over a single channel \cite{Dai_COMST_2018,Ding_ComMag_2017,11008839}.
Furthermore, the performance gains of NOMA depend critically on the composition of user groups and their effective channel strengths \cite{Islam_COMST_2017,Ding2016TVTUserPairingImpact,Ding2017JSACSurvey,Shin2017ComMagMulticellNOMA,11078798}.
Consequently, efficient spectrum utilization in large-scale NOMA networks requires carefully determining how users are distributed across the available channels.

A fundamental difference between spectrum allocation in OMA and NOMA networks lies in the interdependence among allocation decisions.
While under conventional OMA the utility of assigning a user to a channel can often be evaluated independently of other users, under NOMA it depends on the composition of the user group sharing the channel and the resulting SIC decoding order.
This interdependence gives rise to a challenging combinatorial optimization problem, particularly when jointly accounting for uplink (UL) and downlink (DL) communications.
Moreover, as the network scales, the computational burden of centralized optimization and the communication overhead of collecting global channel information motivate the development of efficient distributed solutions.

Motivated by these challenges, we study distributed multi-user spectrum allocation in wireless networks employing a hybrid NOMA--OMA architecture, where multiple serving nodes operate over orthogonal channels and each serving node simultaneously serves a group of users via NOMA.
Our objective is to maximize the network utility while jointly accounting for UL and DL communications.
To this end, we develop a matching-based optimization framework that facilitates the design of an efficient distributed CSMA-based auction algorithm.

\subsection{Multi-User Spectrum Allocation in NOMA Networks}\label{subsec:ua_noma}

Multi-user spectrum allocation in NOMA networks has been extensively studied in the context of user grouping, channel assignment, and power allocation.
User grouping is often optimized jointly with power allocation to improve spectral efficiency under SIC and quality-of-service (QoS) constraints \cite{7557079,8938127,7496633,9682500}.
To address the combinatorial nature of user grouping, various approaches have been developed, including channel-gain-based heuristics, matching-theoretic methods, and iterative optimization procedures \cite{Ding2016TVTUserPairingImpact,8016604,7560605,Ding2016TWCMIMO,Nooh_OJCOMS_2024_UserPairing}.

In networks with multiple serving nodes, user association determines the composition of NOMA groups and the resulting SIC decoding orders, directly affecting achievable communication rates \cite{Dai_COMST_2018,Ding2017JSACSurvey,7560605}.

In \cite{7878674}, the power-controlled system-wide utility maximization (PCSUM) algorithm was developed to address a mixed-integer non-convex joint user association and power allocation problem in small-cell PD-NOMA networks. This algorithm was subsequently employed as a benchmark in \cite{Pirnia_IET_2023}. Other studies have employed matching-theoretic and game-theoretic formulations and low-complexity heuristics to address resource allocation under interference and load coupling \cite{You_TWC_2018_LoadCoupling,Cui2018TWCQoE,Islam_COMST_2017,Dai_COMST_2018,9210807,9353406}.
Recent surveys further highlight the importance of scalable resource allocation mechanisms in emerging NOMA-based network architectures \cite{Ahmed2024COMSTJourneyNGMA,Salim_OJCOMS_2025_CoopNOMA_Survey}.

In this work, we address the interdependence among users sharing spectral resources while jointly accounting for UL and DL communications.
Our focus is on developing a tractable optimization framework that enables efficient distributed spectrum allocation in large-scale NOMA networks without requiring global channel information.

\subsection{Distributed Spectrum Allocation}\label{subsec:dsa_dca}

Distributed spectrum access (DSA) and open spectrum access (OSA) have been extensively studied to enable efficient spectrum utilization with limited coordination among users \cite{ZhaoSadler2007SurveyDSA,cohen2024sinr,paz2026federated}.
Various distributed optimization and learning algorithms have been developed to address spectrum sharing and related network optimization problems under heterogeneous channel conditions, interference constraints, and limited information exchange, with theoretical guarantees on convergence and performance \cite{CohenNedicSrikant2017TAC,GafniCohen2022Access,10854577,10005244,10168898,10410035,10143188,paul2023multi}.

Of particular relevance to our work are distributed channel assignment mechanisms based on CSMA and local contention, which enable efficient resource allocation without centralized coordination \cite{NaparstekLeshem2014TSP,Jiang_TNET_2010,CohenLeshemZehavi2013JSAC}.
Related approaches have been developed for dense wireless networks and heterogeneous interference models, with analytical studies characterizing the performance of distributed solutions relative to centralized optimization \cite{CohenLeshem2016ToN,Boyarski2023TSPDenseD2D,ZafaruddinBistritzLeshemNiyato2019JSAC,MalachiCohen2020WCL}.

In NOMA networks, however, the interdependence among users sharing spectral resources complicates the direct application of conventional distributed channel assignment mechanisms.
To address this challenge, we develop a matching-based approximation that captures the decoding-dependent utilities of NOMA users and enables efficient distributed spectrum allocation through a CSMA-based auction mechanism.

\subsection{Main Results}

We study distributed multi-user spectrum allocation in large-scale NOMA networks, jointly accounting for UL and DL communications.
The key idea is to capture the interdependence among users sharing spectral resources through decoding-dependent utility functions, yielding a tractable matching-based approximation of the original combinatorial optimization problem.
The main contributions are summarized as follows:

\begin{itemize}[leftmargin=1.3em]
    \item \textbf{Matching-based optimization framework:}
    We develop a novel spectrum allocation framework based on decoding-dependent utility functions and locally available channel statistics.
    The resulting approximate network utility maximization problem is formulated as a maximum-weight perfect matching problem, admitting a polynomial-time centralized solution.

    \item \textbf{Distributed algorithm development:}
    We develop a distributed CSMA-based NOMA auction (DCNA) algorithm that combines local utility computations, price updates, and CSMA-based contention to enable efficient spectrum allocation without centralized coordination or global channel information.

    \item \textbf{Theoretical performance analysis:}
    We establish rate approximation bounds and, under the stated auction conditions, prove finite-time convergence of DCNA with probability one and an optimality gap of at most $N\varepsilon$ relative to the centralized matching solution.
    Furthermore, we establish performance bounds relative to the original optimization problem, explicitly separating the matching approximation error from the distributed auction error.
    Under uniformly bounded per-user approximation errors and utility Lipschitz constants, the resulting average utility gap bound is independent of the network size.

    \item \textbf{Numerical evaluation:}
    Numerical results demonstrate near-optimal performance in small-scale networks.
    In large-scale networks, DCNA achieves essentially the same performance as its centralized counterpart while significantly outperforming the considered baseline methods.
\end{itemize}

\section{System Model and Problem Formulation}

\subsection{Network Model and Notation}

We consider a wireless network with $X$ serving nodes (e.g., base stations (BSs), access points, or relay nodes) and $N$ users (UEs).
For convenience, we refer to the serving nodes as BSs.
Let $\mathcal{B}=\{1,\ldots,X\}$ and $\mathcal{U}=\{1,\ldots,N\}$ denote the index sets of BSs and users, respectively.
Each user communicates with the same serving BS in both uplink (UL) and downlink (DL).

We consider a hybrid NOMA--OMA architecture in which different BSs operate over orthogonal channels, while the $K$ users assigned to each BS share the same time-frequency resources via NOMA, with $K\geq 2$.
We focus on the full-load regime, where $N=KX$.

\begin{figure}[ht]
    \centering
    \includegraphics[width=\linewidth]{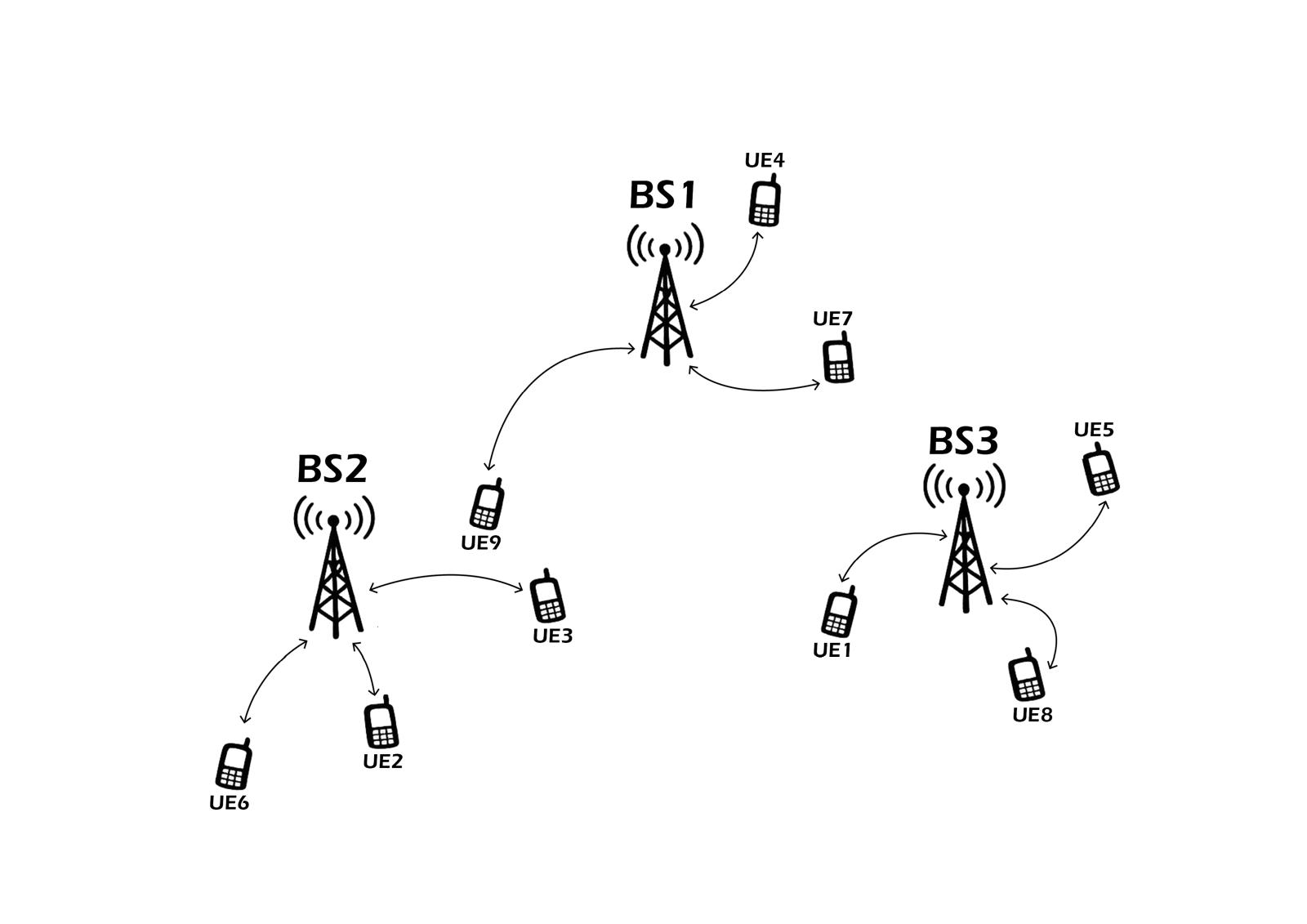}
    \caption{An illustration of the network model with $X=3$, $K=3$, and $N=9$, showing possible user allocations.}
    \label{fig:system_model}
\end{figure}

Let $A\in\{0,1\}^{N\times X}$ denote the spectrum allocation matrix, where
\begin{equation}
A_{u,b}=
\begin{cases}
1,& \text{if user $u$ is assigned to BS $b$,}\\
0,& \text{otherwise.}
\end{cases}
\end{equation}
A feasible allocation satisfies
\begin{equation}
\begin{aligned}
\sum_{b\in\mathcal{B}} A_{u,b}&=1,
&&\forall u\in\mathcal{U},\\
\sum_{u\in\mathcal{U}} A_{u,b}&=K,
&&\forall b\in\mathcal{B}.
\end{aligned}
\label{eq:capacity-generalK}
\end{equation}
Thus, each user is assigned to exactly one BS, and each BS serves the set of users $\mathcal{U}_b=\{u\in\mathcal{U}:A_{u,b}=1\}$, with $|\mathcal{U}_b|=K$, in both UL and DL per scheduling interval.
Fig.~\ref{fig:system_model} illustrates the considered network model.

Let $h^{\UL}_{u,b}$ and $h^{\DL}_{u,b}$ denote the UL and DL channel coefficients between user $u$ and BS $b$, respectively.
We assume identical average channel power gains in both directions, defined as
\begin{equation}
G_{u,b}\triangleq
\E\!\left[|h^{\UL}_{u,b}|^2\right]
=
\E\!\left[|h^{\DL}_{u,b}|^2\right].
\end{equation}
Additive white Gaussian noise (AWGN) with power $\sigma^2=N_0B$ is assumed at all receivers, where $N_0$ is the noise power spectral density and $B$ is the channel bandwidth.
Since BSs operate over orthogonal channels, only intra-cell interference and thermal noise are considered.

All users transmit with a given power $P^{\UL}$, and each BS $b$ has a given DL power budget $P_b^{\DL}$.
Each user has access to its average channel power gains with respect to its candidate BSs, and each BS has access to those of users within its coverage area.
Spectrum allocation is performed based on effective rate metrics evaluated using these average channel gains.

\subsection{Power-Domain NOMA}
\label{Power-Domain-NOMA}

For a given spectrum allocation, let $\{u_{1,b},\ldots,u_{K,b}\}$ denote the users assigned to BS $b$, indexed in increasing order of their average channel power gains, i.e.,
\begin{equation}
G_{1,b}\leq G_{2,b}\leq\cdots\leq G_{K,b},
\end{equation}
where $G_{j,b}\triangleq G_{u_{j,b},b}$. Ties are resolved using a fixed user-index ordering. This indexing is used for both UL and DL communications.

\paragraph*{Downlink NOMA}
Following DL NOMA principles~\cite{Dai_COMST_2018}, each BS $b$ superposes the signals intended for its $K$ users using a given power allocation vector $\bm{\alpha}_b=(\alpha_{1,b},\ldots,\alpha_{K,b})$, where $\alpha_{j,b}>0$ and $\sum_{j=1}^{K}\alpha_{j,b}=1$.
Each user removes the signals intended for users with weaker channel gains before decoding its own signal.
Assuming perfect SIC, the effective signal-to-interference-plus-noise ratio (SINR) and corresponding rate metric of user $u_{j,b}$ are given by
\begin{equation}
\SINR^{\DL}_{j,b}
=
\frac{\alpha_{j,b}P_b^{\DL}G_{j,b}}
{\sigma^2+P_b^{\DL}G_{j,b}\sum_{k=j+1}^{K}\alpha_{k,b}},
\label{eq:sinr-dl}
\end{equation}
\begin{equation}
R^{\mathrm{NOMA},\DL}_{j,b}
=
\log_2\!\left(1+\SINR^{\DL}_{j,b}\right).
\label{eq:rate-dl}
\end{equation}

\paragraph*{Uplink NOMA}
In UL NOMA, the $K$ users assigned to BS $b$ transmit simultaneously over the same channel, and the BS performs SIC in decreasing order of average received power.
Since all users transmit with the same power $P^{\UL}$, the UL decoding order is the reverse of the DL decoding order.
Assuming perfect SIC, the effective SINR and corresponding rate metric of user $u_{j,b}$ are given by
\begin{equation}
\SINR^{\UL}_{j,b}
=
\frac{P^{\UL}G_{j,b}}
{\sigma^2+P^{\UL}\sum_{k=1}^{j-1}G_{k,b}},
\label{eq:sinr-ul}
\end{equation}
\begin{equation}
R^{\mathrm{NOMA},\UL}_{j,b}
=
\log_2\!\left(1+\SINR^{\UL}_{j,b}\right).
\label{eq:rate-ul}
\end{equation}
Throughout this work, we refer to these spectral efficiency metrics as rates, expressed in bits/s/Hz. These effective rate metrics are evaluated using average channel power gains and therefore do not generally coincide with the ergodic rates under instantaneous fading.

\subsection{Problem Formulation}
\label{subsec:problem-formulation}

Let $\mathbb{M}$ denote the set of all feasible spectrum allocations satisfying \eqref{eq:capacity-generalK}.
For a given allocation $\mathcal{M}\in\mathbb{M}$, let $\mathrm{Rate}_u(\mathcal{M})$ denote a rate metric that jointly accounts for the UL and DL rates of user $u$ (e.g., their sum or minimum).
Let $U(\cdot)$ be a concave and monotonically increasing utility function.
We aim to solve the following network utility maximization (NUM) problem~\cite{srikant2014communication}:
\begin{equation}
\label{eq:net-utility-general}
\max_{\mathcal{M}\in\mathbb{M}}
\sum_{u\in\mathcal{U}} U\!\left(\mathrm{Rate}_u(\mathcal{M})\right).
\end{equation}

The main challenge in solving \eqref{eq:net-utility-general} is that the utility of each user depends not only on its assigned BS but also on the other users assigned to that BS and the resulting SIC decoding order.
This interdependence, together with the combinatorial nature of the problem, complicates the development of efficient distributed solutions.
In the following, we develop a tractable matching-based approximation and a distributed CSMA-based auction algorithm for solving the resulting optimization problem.

\section{Proposed Spectrum Allocation Approach}
\label{sec:algorithms}

In this section, we develop a distributed approach to solving the network utility maximization problem in \eqref{eq:net-utility-general}.
The key idea is to capture the interdependence among users sharing spectral resources through decoding-dependent rate approximations based on local channel statistics.
This yields a tractable matching-based optimization problem, which facilitates the development of an efficient distributed CSMA-based auction algorithm.

\subsection{Matching-Based Optimization Framework}
\label{subsec:matching-framework}

The main difficulty in solving \eqref{eq:net-utility-general} arises from the coupling between spectrum allocation decisions and the achievable rates of users sharing spectral resources.
Unlike conventional OMA-based allocation, the utility of assigning a user to a BS in a NOMA network depends on the composition of its NOMA group, which determines the relative channel strengths, SIC decoding positions, and resulting UL and DL rates.
To address this difficulty, we develop a slot-based representation combined with a local approximation of the residual UL interference, enabling individual user utilities to be evaluated independently of other allocation decisions.

\paragraph*{Slot-Based Spectrum Allocation Representation}

We represent each BS $b\in\mathcal{B}$ by $K$ indexed slots corresponding to potential SIC decoding positions.
The slot indices $r\in\{1,\ldots,K\}$ follow the weak-to-strong channel gain ordering introduced in Section~\ref{Power-Domain-NOMA}, accounting for the reverse UL and DL decoding orders through \eqref{eq:sinr-dl} and \eqref{eq:sinr-ul}.

Let
\begin{equation}
\mathcal{S}\triangleq
\{(b,r):b\in\mathcal{B},~r=1,\ldots,K\}
\end{equation}
denote the set of slots, where $|\mathcal{S}|=KX=N$ under the full-load assumption.
Let $Z\in\{0,1\}^{N\times N}$ denote the user-slot allocation matrix, where
\begin{equation}
\label{eq:Zinalg}
Z_{u,(b,r)}=
\begin{cases}
1,& \text{if user $u$ is assigned to slot $(b,r)$,}\\
0,& \text{otherwise.}
\end{cases}
\end{equation}
A feasible user-slot allocation satisfies
\begin{align}
\sum_{(b,r)\in\mathcal{S}}Z_{u,(b,r)}
&=1, &&\forall u\in\mathcal{U},
\label{eq:one-slot-per-user}\\
\sum_{u\in\mathcal{U}}Z_{u,(b,r)}
&=1, &&\forall (b,r)\in\mathcal{S}.
\label{eq:one-user-per-slot}
\end{align}
The corresponding spectrum allocation matrix is given by
\begin{equation}
\label{eq:A-from-Z}
A_{u,b}=\sum_{r=1}^{K}Z_{u,(b,r)}.
\end{equation}
Every feasible user-slot allocation induces a feasible spectrum allocation satisfying \eqref{eq:capacity-generalK}.
Conversely, any feasible spectrum allocation can be represented by assigning the $K$ users associated with each BS to its $K$ slots.

Enforcing consistency between the assigned slots and the actual channel gain ordering would introduce additional coupling among allocation decisions.
To retain a tractable optimization structure, we relax these ordering constraints during matching.
The assigned slots therefore represent potential decoding positions used for utility evaluation, whereas the actual SIC decoding positions are determined by the channel gains of the assigned users.

\paragraph*{Local Interference Approximation}

For a given decoding position $r$, the DL rate in \eqref{eq:rate-dl} depends on the channel gain $G_{u,b}$, the BS transmit power $P_b^{\DL}$, and the power allocation vector $\bm{\alpha}_b$, but not on the individual channel gains of the other users.
In contrast, the residual UL interference in \eqref{eq:sinr-ul} explicitly depends on the channel gains of users occupying weaker positions, whose identities are unknown prior to spectrum allocation.

To approximate this interference, each BS $b$ computes $K$ ordered channel gain quantiles
$\gamma_{b,1}\leq\cdots\leq\gamma_{b,K}$
from its locally available channel gains, corresponding to predefined quantile levels $0<q_1<\cdots<q_K<1$.
We define the normalized residual UL interference approximation associated with slot $(b,r)$ as
\begin{equation}
S^{\mathrm{typ}}_{b,(r)}
\triangleq
\sum_{m=1}^{r-1}\gamma_{b,m}.
\label{eq:Styp}
\end{equation}
The corresponding residual interference power is
$P^{\UL}S^{\mathrm{typ}}_{b,(r)}$.
By construction,
\begin{equation}
0=S^{\mathrm{typ}}_{b,(1)}
\leq S^{\mathrm{typ}}_{b,(2)}
\leq\cdots\leq S^{\mathrm{typ}}_{b,(K)}.
\end{equation}
This reflects the UL SIC structure: the weakest user is decoded last without residual intra-group interference under perfect SIC, whereas the strongest user is decoded first and experiences interference from all other users in its group.

The quantile levels can be selected to characterize representative channel strength ranges, e.g., using evenly spaced levels.
Each BS periodically broadcasts its $K$ channel gain summaries, enabling users to approximate the position-dependent UL interference without knowing the identities or individual channel gains of co-scheduled users.
The approximation accuracy is analyzed in Section~\ref{subsec:proxy-fidelity}.

\paragraph*{Local Rate and Utility Computation}

Using its local channel gains and the information broadcast by BSs, each user $u$ computes the approximate UL and DL sum-rate associated with each candidate slot $(b,r)$ as
\begin{align}
W_{u,(b,r)}
&\triangleq
\log_2\!\left(
1+\frac{\alpha_{r,b}P_b^{\DL}G_{u,b}}
{\sigma^2+P_b^{\DL}G_{u,b}
\sum_{k=r+1}^{K}\alpha_{k,b}}
\right)
\nonumber\\
&\quad+
\log_2\!\left(
1+\frac{P^{\UL}G_{u,b}}
{\sigma^2+P^{\UL}S^{\mathrm{typ}}_{b,(r)}}
\right).
\label{eq:Walg}
\end{align}
The first term represents the DL rate at decoding position $r$, while the second represents the corresponding UL rate under the proposed interference approximation.
The position determines the allocated DL power fraction and residual interference in both directions.
Consequently, slot preferences depend on the combined UL and DL contributions rather than solely on individual channel gains.

Other rate metrics, such as the minimum of the UL and DL rates, can be incorporated by replacing the sum in \eqref{eq:Walg} with the corresponding metric.
The following theoretical and numerical analyses focus on the UL and DL sum-rate metric.

For a feasible user-slot allocation $Z$, the approximate rate of user $u$ is given by
\begin{equation}
\label{eq:rate_metric_from_ZW}
\widetilde{\mathrm{Rate}}_u(Z)
=
\sum_{(b,r)\in\mathcal{S}}
Z_{u,(b,r)}W_{u,(b,r)}.
\end{equation}

\paragraph*{Weight Matrix Construction}

For each BS $b$, define the BS-specific rate weight matrix
$W_b\in\mathbb{R}^{N\times K}$ as
\begin{equation}
W_b\triangleq
\begin{bmatrix}
W_{1,(b,1)} & \cdots & W_{1,(b,K)}\\
\vdots & \ddots & \vdots\\
W_{N,(b,1)} & \cdots & W_{N,(b,K)}
\end{bmatrix}.
\label{eq:bs-weight-matrix}
\end{equation}
Concatenating these matrices yields the overall rate weight matrix
\begin{equation}
W\triangleq
\begin{bmatrix}
W_1 & W_2 & \cdots & W_X
\end{bmatrix}
\in\mathbb{R}^{N\times N}.
\label{eq:global-weight-matrix}
\end{equation}
Thus, expanding each BS into $K$ slots enables one-to-one assignment mechanisms while retaining the allocation of multiple users to each BS.

For a general utility function $U(\cdot)$, define the utility weights
\begin{equation}
\bar{W}_{u,(b,r)}
\triangleq U\!\left(W_{u,(b,r)}\right),
\label{eq:utility-weight}
\end{equation}
and denote the corresponding utility weight matrix by
$\bar{W}\in\mathbb{R}^{N\times N}$.
For $U(x)=x$, we have $\bar{W}=W$.

\paragraph*{Matching-Based Optimization}

Let $\mathcal{Z}$ denote the set of binary user-slot allocation matrices satisfying \eqref{eq:one-slot-per-user} and \eqref{eq:one-user-per-slot}.
The approximate network utility maximization problem is
\begin{equation}
\max_{Z\in\mathcal{Z}}
\sum_{u\in\mathcal{U}}
U\!\left(\widetilde{\mathrm{Rate}}_u(Z)\right).
\label{eq:approximate-num}
\end{equation}
Since each user is assigned to exactly one slot, for any $Z\in\mathcal{Z}$,
\begin{align}
U\!\left(\widetilde{\mathrm{Rate}}_u(Z)\right)
&=
U\!\left(
\sum_{(b,r)\in\mathcal{S}}
Z_{u,(b,r)}W_{u,(b,r)}
\right)
\nonumber\\
&=
\sum_{(b,r)\in\mathcal{S}}
Z_{u,(b,r)}
U\!\left(W_{u,(b,r)}\right).
\label{eq:utility-linearization}
\end{align}
Hence, even for nonlinear utility functions, the approximate objective is linear in the binary allocation variables, yielding
\begin{equation}
\label{eq:net-opt-Z}
\max_{Z\in\mathcal{Z}}
\sum_{u\in\mathcal{U}}
\sum_{(b,r)\in\mathcal{S}}
Z_{u,(b,r)}\bar{W}_{u,(b,r)}.
\end{equation}

Problem~\eqref{eq:net-opt-Z} is a maximum-weight perfect matching problem on a bipartite graph whose vertex sets correspond to users and slots, with edge weights $\bar{W}_{u,(b,r)}$.
Each perfect matching satisfies the original spectrum allocation constraints through \eqref{eq:A-from-Z}.

The approximation arises from two sources: the residual UL interference approximation and the relaxation of consistency between assigned slots and actual SIC decoding positions.
After matching, the actual decoding order within each BS is determined by the channel gains of its assigned users.
The impact of both approximation components is analyzed in Section~\ref{sec:theory}.

\paragraph*{Local Information Requirements}

The utility weights can be computed locally using the following information:
\begin{itemize}[leftmargin=1.3em]
    \item \textbf{BS $b$:}
    Local channel gains, the DL power allocation vector $\bm{\alpha}_b$, transmit power $P_b^{\DL}$, and channel gain summaries $\{\gamma_{b,m}\}_{m=1}^{K}$.
    In the distributed implementation, each BS additionally maintains its $K$ slot prices and allocation states.
    \item \textbf{User $u$:}
    Local channel gains $\{G_{u,b}\}$ to candidate BSs, transmit power $P^{\UL}$, and broadcast information from these BSs, including channel gain summaries and DL power parameters.
    In the distributed implementation, users additionally receive the slot prices.
\end{itemize}

While the centralized solution constructs the entire utility weight matrix $\bar{W}$ at a network controller, the distributed solution requires each user to compute only its own utility weights.
Thus, the proposed framework enables distributed spectrum allocation without constructing the global utility weight matrix at a single network entity.

\subsection{Centralized Solution}
\label{subsec:centralized}

The matching-based optimization problem in \eqref{eq:net-opt-Z} admits an efficient centralized solution using a standard assignment algorithm.
A network controller collects the channel gains and BS-local statistics required to construct the utility weight matrix $\bar{W}\in\mathbb{R}^{N\times N}$.
The optimal user-slot allocation $Z^\star$ is then obtained using the Hungarian algorithm, with worst-case computational complexity $\mathcal{O}(N^3)$.

The resulting centralized NOMA maximum matching (CNMM) algorithm is summarized in Algorithm~\ref{alg:central}.
It provides an optimal solution to the matching-based approximation and serves as a benchmark for evaluating the proposed distributed algorithm.

\begin{algorithm}[!t]
\caption{Centralized NOMA Maximum Matching (CNMM)}
\label{alg:central}
\begin{algorithmic}[1]
\REQUIRE Channel gains $\{G_{u,b}\}$, power parameters, DL power allocation vectors $\{\bm{\alpha}_b\}$, and channel gain quantiles $\{\gamma_{b,m}\}$.
\ENSURE User-slot allocation $Z^\star$ and spectrum allocation $A^{\mathrm{CNMM}}$.
\FOR{each BS $b\in\mathcal{B}$}
    \FOR{each slot $r=1,\ldots,K$}
        \STATE Compute $S^{\mathrm{typ}}_{b,(r)}$ using \eqref{eq:Styp}.
        \FOR{each user $u\in\mathcal{U}$}
            \STATE Compute $W_{u,(b,r)}$ using \eqref{eq:Walg}.
            \STATE Set $\bar{W}_{u,(b,r)}\leftarrow U(W_{u,(b,r)})$.
        \ENDFOR
    \ENDFOR
\ENDFOR
\STATE Apply the Hungarian algorithm to $\bar{W}$ to obtain $Z^\star$ solving \eqref{eq:net-opt-Z}.
\STATE Obtain $A^{\mathrm{CNMM}}$ from $Z^\star$ using \eqref{eq:A-from-Z}.
\STATE \textbf{return} $(Z^\star,A^{\mathrm{CNMM}})$.
\end{algorithmic}
\end{algorithm}

\subsection{Distributed CSMA-Based NOMA Auction}
\label{subsec:distributed}

While CNMM provides an efficient solution to \eqref{eq:net-opt-Z}, it requires collecting global channel information and constructing the entire utility weight matrix at a central controller.
To overcome these limitations, we develop a distributed CSMA-based NOMA auction (DCNA) algorithm, building on the distributed auction mechanism in~\cite{NaparstekLeshem2014TSP}.
DCNA exploits the matching-based formulation to perform spectrum allocation through local utility computations, distributed price updates, and CSMA-based contention.

\paragraph*{Local Information and Signaling}
Each user $u$ maintains a candidate slot set $\mathcal{S}_u\subseteq\mathcal{S}$ and computes the corresponding utility weights using its local channel gains and the statistics broadcast by candidate BSs.
Each BS maintains a nonnegative price $p_s$ for each of its slots $s=(b,r)$ and broadcasts its current prices and channel gain summaries over a control channel.
Each broadcast thus consists of $\mathcal{O}(K)$ scalars.
Users communicate with BSs through short allocation requests and acknowledgments, without exchanging global channel information.
The utility weights remain fixed throughout each auction execution.

\paragraph*{Distributed Auction Mechanism}
For notational convenience, let $\bar{W}_{u,s}$ denote the utility weight associated with user $u$ and slot $s=(b,r)$.
Given the current slot prices, each unassigned user $u$ computes its surplus for each candidate slot as
\begin{equation}
\pi_{s,u}\triangleq\bar{W}_{u,s}-p_s,
\qquad s\in\mathcal{S}_u.
\end{equation}
The user identifies its preferred slot
\begin{equation}
s_u^{(1)}\in\argmax_{s\in\mathcal{S}_u}\pi_{s,u},
\end{equation}
and computes its best and second-best surpluses as
\begin{align}
\pi_u^{(1)}
&=\pi_{s_u^{(1)},u},\\
\pi_u^{(2)}
&=\max_{s\in\mathcal{S}_u\setminus\{s_u^{(1)}\}}
\pi_{s,u}.
\end{align}
We assume that each user has at least two candidate slots.
The corresponding surplus gap is given by
\begin{equation}
g_u\triangleq\pi_u^{(1)}-\pi_u^{(2)}.
\end{equation}
Following the $\varepsilon$-auction rule, user $u$ computes its bid for the preferred slot as
\begin{equation}
b_{s_u^{(1)},u}
=p_{s_u^{(1)}}+g_u+\varepsilon,
\end{equation}
where $\varepsilon>0$ controls the price increments and the accuracy of the auction solution.

\paragraph*{CSMA-Based Contention}
To resolve contention among users competing for spectral resources, DCNA employs a bid-dependent CSMA backoff mechanism.
Each competing user draws a backoff timer $\tau_u$ according to
\begin{equation}
\tau_u\sim
\mathrm{Exp}\!\left(
\beta_{\mathrm{csma}}b_{s_u^{(1)},u}
\right),
\end{equation}
where $\beta_{\mathrm{csma}}>0$ is a backoff parameter.
Thus, users submitting higher bids are more likely to access the control channel earlier, while simultaneous timer expirations occur with probability zero for independent timers.

Upon expiration of its timer, a user transmits an allocation request containing its preferred slot index and bid, provided that the corresponding contention channel is idle.
Upon receiving a valid request with a bid exceeding the current slot price, the BS assigns the slot to the requesting user, updates its price to the accepted bid, and acknowledges the allocation.
If the slot was previously occupied, the previous holder becomes unassigned and resumes contention.
Unsuccessful users update their surpluses and bids using the latest available prices before subsequent contention attempts.

The price updates gradually reduce the surplus associated with highly demanded slots, encouraging users to compete for alternative slots.
The auction seeks a feasible one-to-one user-slot allocation, with each user assigned to exactly one slot and each slot occupied by exactly one user.

The theoretical convergence analysis assumes that successful contention events implement sequential auction updates based on current slot prices.
In practical implementations, delayed price information and concurrent updates across BSs may affect these dynamics.
The convergence guarantees in Section~\ref{subsec:csma-convergence} apply under the stated auction execution conditions.

\paragraph*{Node-Level Implementation}
The UE-side and BS-side procedures of DCNA are summarized in Algorithms~\ref{alg:ue-distributed} and~\ref{alg:bs-distributed}, respectively.
Both procedures rely on local information and control signaling.

\begin{algorithm}[!t]
\caption{DCNA: UE-Side Procedure}
\label{alg:ue-distributed}
\begin{algorithmic}[1]
\REQUIRE User $u$, candidate slot set $\mathcal{S}_u$, local channel gains $\{G_{u,b}\}$, auction parameter $\varepsilon$, and backoff parameter $\beta_{\mathrm{csma}}$.
\STATE Initialize user $u$ as unassigned.
\STATE Obtain BS-local statistics and compute $\bar{W}_{u,s}$ for all $s\in\mathcal{S}_u$.
\LOOP
    \STATE Receive current slot prices and allocation notifications.
    \IF{user $u$ is unassigned}
        \STATE Compute surpluses $\pi_{s,u}$ for all $s\in\mathcal{S}_u$.
        \STATE Determine $s_u^{(1)}$, $\pi_u^{(1)}$, and $\pi_u^{(2)}$.
        \STATE Compute the bid
        \[
        b_{s_u^{(1)},u}\leftarrow
        p_{s_u^{(1)}}+
        \pi_u^{(1)}-\pi_u^{(2)}+\varepsilon.
        \]
        \STATE Draw a backoff timer
        \[
        \tau_u\sim\mathrm{Exp}
        \left(\beta_{\mathrm{csma}}b_{s_u^{(1)},u}\right).
        \]
        \STATE Run CSMA contention for slot $s_u^{(1)}$.
        \IF{the allocation request is acknowledged}
            \STATE Mark user $u$ as assigned to $s_u^{(1)}$.
        \ENDIF
    \ENDIF
    \IF{the current allocation of user $u$ is revoked}
        \STATE Mark user $u$ as unassigned.
    \ENDIF
\ENDLOOP
\end{algorithmic}
\end{algorithm}

\begin{algorithm}[!t]
\caption{DCNA: BS-Side Procedure}
\label{alg:bs-distributed}
\begin{algorithmic}[1]
\REQUIRE BS $b$, local channel gains $\{G_{u,b}\}$, and number of slots $K$.
\STATE Initialize $p_{(b,r)}\leftarrow 0$ and mark all slots as unoccupied.
\STATE Compute the channel gain quantiles $\{\gamma_{b,m}\}_{m=1}^{K}$.
\LOOP
    \STATE Broadcast the channel gain summaries and current slot prices.
    \FOR{each slot $s=(b,r)$}
        \IF{a valid request from user $u$ with bid $b_{s,u}>p_s$ is received}
            \IF{slot $s$ is occupied}
                \STATE Notify the previous holder that its allocation is revoked.
            \ENDIF
            \STATE Assign slot $s$ to user $u$.
            \STATE Update the price $p_s\leftarrow b_{s,u}$.
            \STATE Acknowledge the allocation to user $u$.
        \ENDIF
    \ENDFOR
\ENDLOOP
\end{algorithmic}
\end{algorithm}

Upon reaching a feasible user-slot allocation $\hat{Z}$, the corresponding spectrum allocation $\hat{A}$ is obtained through \eqref{eq:A-from-Z}.
Unlike CNMM, DCNA does not require constructing a global utility weight matrix or collecting channel information at a central controller.
Instead, the computational and signaling tasks are distributed across users and BSs.
The theoretical properties of the proposed framework and the performance of DCNA are analyzed in the following section.

\section{Theoretical Performance Analysis}
\label{sec:theory}

In this section, we analyze the theoretical properties of the proposed spectrum allocation framework.
We first establish bounds on the rate approximation, followed by an analysis of the matching formulation and the convergence and near-optimality of DCNA.
We then establish performance guarantees relative to the original network utility maximization problem and discuss computational complexity and signaling overhead.

\subsection{Rate Approximation Bounds}
\label{subsec:proxy-fidelity}

The approximate rates in \eqref{eq:Walg} are computed using the residual UL interference approximation in \eqref{eq:Styp}.
We first characterize the accuracy of this approximation for a given SIC decoding position.

Consider a feasible spectrum allocation and let $\{u_{1,b},\ldots,u_{K,b}\}$ denote the users assigned to BS $b$, ordered according to their average channel gains as in Section~\ref{Power-Domain-NOMA}.
The normalized residual UL interference experienced by user $u_{r,b}$ is given by
\begin{equation}
\label{eq:S-true}
S^{\mathrm{true}}_{b,(r)}
\triangleq
\sum_{m=1}^{r-1}G_{u_{m,b},b}.
\end{equation}
Consider nonnegative lower and upper interference bounds satisfying
\begin{equation}
\label{eq:S-bounds}
S^{-}_{b,(r)}
\leq S^{\mathrm{true}}_{b,(r)}
\leq S^{+}_{b,(r)}.
\end{equation}
Such bounds can be obtained from local channel gain statistics.
For example, if $G_b^{\min}$ and $G_b^{\max}$ denote the minimum and maximum channel gains among all users eligible for allocation to BS $b$, respectively, then
\begin{equation}
S^{-}_{b,(r)}=(r-1)G_b^{\min},\quad
S^{+}_{b,(r)}=(r-1)G_b^{\max}.
\end{equation}
Tighter bounds may be obtained using quantile bands when they satisfy \eqref{eq:S-bounds}.

For notational convenience, let $D_{u,(b,r)}$ denote the DL rate term in \eqref{eq:Walg}, and define
\begin{equation}
f_{u,b}(s)
\triangleq
\log_2\!\left(
1+\frac{P^{\UL}G_{u,b}}
{\sigma^2+P^{\UL}s}
\right).
\end{equation}
The approximate rate in \eqref{eq:Walg} can thus be written as
\begin{equation}
W_{u,(b,r)}
=
D_{u,(b,r)}
+
f_{u,b}(S^{\mathrm{typ}}_{b,(r)}).
\end{equation}
We define the corresponding lower and upper rate bounds as
\begin{align}
W^{-}_{u,(b,r)}
&\triangleq D_{u,(b,r)}
+f_{u,b}(S^{+}_{b,(r)}),\\
W^{+}_{u,(b,r)}
&\triangleq D_{u,(b,r)}
+f_{u,b}(S^{-}_{b,(r)}).
\end{align}

\begin{lemma}[Rate approximation bounds]
\label{lem:surrogate-fidelity}
Consider a user $u$ occupying actual SIC decoding position $r$ at BS $b$.
Under \eqref{eq:S-bounds}, its UL and DL sum-rate satisfies
\begin{equation}
W^{-}_{u,(b,r)}
\leq R^{\mathrm{true}}_{u,(b,r)}
\leq W^{+}_{u,(b,r)}.
\end{equation}
Furthermore, if
$S^{-}_{b,(r)}\leq S^{\mathrm{typ}}_{b,(r)}
\leq S^{+}_{b,(r)}$, then
\begin{equation}
\left|
R^{\mathrm{true}}_{u,(b,r)}
-W_{u,(b,r)}
\right|
\leq
W^{+}_{u,(b,r)}-W^{-}_{u,(b,r)}.
\end{equation}
\end{lemma}

\begin{IEEEproof}
For a user occupying SIC decoding position $r$, the DL component in \eqref{eq:Walg} coincides with its DL rate in \eqref{eq:rate-dl}.
Its UL rate is given by
$f_{u,b}(S^{\mathrm{true}}_{b,(r)})$.
Since $f_{u,b}(s)$ is monotonically nonincreasing in $s\geq 0$, it follows from \eqref{eq:S-bounds} that
\begin{align}
f_{u,b}(S^{+}_{b,(r)})
&\leq f_{u,b}(S^{\mathrm{true}}_{b,(r)})\nonumber\\
&\leq f_{u,b}(S^{-}_{b,(r)}).
\end{align}
Adding the common DL rate establishes the first result.
Under the additional condition on $S^{\mathrm{typ}}_{b,(r)}$, the approximate rate also lies in the same interval, establishing the second result.
\end{IEEEproof}

Lemma~\ref{lem:surrogate-fidelity} characterizes the interference approximation error for a given decoding position.
The accuracy of the overall matching approximation also depends on the correspondence between the assigned slots and the actual SIC decoding positions.

Specifically, for a feasible user-slot allocation $Z$, let $b_u$ and $r_u$ denote the BS and slot assigned to user $u$, respectively, and let $\rho_u$ denote its actual SIC decoding position within BS $b_u$.
By the triangle inequality,
\begin{align}
&\left|
R^{\mathrm{true}}_{u,(b_u,\rho_u)}
-W_{u,(b_u,r_u)}
\right|\nonumber\\
&\quad\leq
\left|
R^{\mathrm{true}}_{u,(b_u,\rho_u)}
-W_{u,(b_u,\rho_u)}
\right|\nonumber\\
&\qquad+
\left|
W_{u,(b_u,\rho_u)}
-W_{u,(b_u,r_u)}
\right|.
\label{eq:total-rate-error}
\end{align}
The first term captures the interference approximation error, while the second captures the discrepancy between the assigned slot and the actual decoding position.
Define
\begin{equation}
\Delta_{u,(b,r)}
\triangleq
W^{+}_{u,(b,r)}-W^{-}_{u,(b,r)}.
\end{equation}
Under the conditions of Lemma~\ref{lem:surrogate-fidelity}, summing \eqref{eq:total-rate-error} over all users yields
\begin{align}
&\left|
\sum_{u\in\mathcal{U}}
R^{\mathrm{true}}_{u,(b_u,\rho_u)}
-
\sum_{u\in\mathcal{U}}W_{u,(b_u,r_u)}
\right|\nonumber\\
&\quad\leq
\sum_{u\in\mathcal{U}}
\left(
\Delta_{u,(b_u,\rho_u)}
+
\left|
W_{u,(b_u,\rho_u)}
-W_{u,(b_u,r_u)}
\right|
\right).
\label{eq:network_fidelity_bounds}
\end{align}
Thus, the approximation error bound decreases as the interference bounds become tighter and the discrepancy between the assigned slots and actual decoding positions decreases.

\subsection{Matching Equivalence and Centralized Optimality}
\label{subsec:matching-equivalence}

We next characterize the relationship between feasible spectrum allocations and feasible user-slot allocations, and establish the optimality of the centralized solution to the approximate problem.

Let
\begin{equation}
\label{eq:A-feasible}
\mathcal{A}
\triangleq
\left\{
A\in\{0,1\}^{N\times X}:
A\text{ satisfies }\eqref{eq:capacity-generalK}
\right\}
\end{equation}
denote the set of feasible spectrum allocation matrices, and recall that $\mathcal{Z}$ denotes the set of feasible user-slot allocation matrices defined in Section~\ref{subsec:matching-framework}.

\begin{theorem}[Matching equivalence]
\label{thm:role-aware-reduction}
Consider the mapping $\Phi:\mathcal{Z}\rightarrow\mathcal{A}$ defined by \eqref{eq:A-from-Z}.
The following properties hold:
\begin{enumerate}[label=(\roman*),leftmargin=1.2em]
\item Every feasible spectrum allocation $A\in\mathcal{A}$ can be represented by a feasible user-slot allocation $Z\in\mathcal{Z}$, and
\begin{equation}
\Phi(\mathcal{Z})=\mathcal{A}.
\label{eq:image-equals-A}
\end{equation}
\item Each feasible spectrum allocation corresponds to exactly
\begin{equation}
|\Phi^{-1}(A)|=(K!)^X
\label{eq:fiber-cardinality}
\end{equation}
feasible user-slot allocations.
\item Problem~\eqref{eq:net-opt-Z} is a maximum-weight perfect matching problem, and its linear programming relaxation admits a binary optimal solution.
\end{enumerate}
\end{theorem}

\begin{IEEEproof}
For any $A\in\mathcal{A}$, exactly $K$ users are assigned to each BS.
Assigning these users to its $K$ slots according to any permutation produces a feasible $Z\in\mathcal{Z}$ satisfying $\Phi(Z)=A$.
Conversely, for every $Z\in\mathcal{Z}$, \eqref{eq:A-from-Z} and the matching constraints yield
\begin{align}
\sum_{b\in\mathcal{B}}A_{u,b}
&=
\sum_{b\in\mathcal{B}}\sum_{r=1}^{K}
Z_{u,(b,r)}
=1,\quad \forall u\in\mathcal{U},\\
\sum_{u\in\mathcal{U}}A_{u,b}
&=
\sum_{r=1}^{K}\sum_{u\in\mathcal{U}}
Z_{u,(b,r)}
=K,\quad \forall b\in\mathcal{B}.
\end{align}
Moreover, since each user is assigned to exactly one slot, $A_{u,b}\in\{0,1\}$.
Hence, $\Phi(Z)\in\mathcal{A}$, establishing (i).

For each BS, there are exactly $K!$ permutations of its assigned users over its $K$ slots.
Since these permutations are independent across BSs, each feasible $A$ corresponds to $(K!)^X$ distinct user-slot allocations, proving (ii).

Finally, the constraints defining $\mathcal{Z}$ enforce a one-to-one correspondence between users and slots.
Thus, \eqref{eq:net-opt-Z} is a maximum-weight perfect matching problem.
Its linear programming relaxation is the Birkhoff polytope, whose extreme points are permutation matrices.
Since the objective is linear in $Z$, an optimal solution can always be attained at a binary extreme point, proving (iii).
\end{IEEEproof}

\begin{corollary}[Centralized optimality]
\label{cor:hungarian}
Algorithm~\ref{alg:central} obtains a globally optimal solution to the approximate network utility maximization problem in \eqref{eq:net-opt-Z}, with worst-case assignment complexity $\mathcal{O}(N^3)$.
\end{corollary}

\begin{IEEEproof}
By Theorem~\ref{thm:role-aware-reduction}, problem~\eqref{eq:net-opt-Z} is a linear assignment problem with $N$ users and $N$ slots.
The Hungarian algorithm solves this problem optimally in $\mathcal{O}(N^3)$ time.
\end{IEEEproof}

Theorem~\ref{thm:role-aware-reduction} establishes that the matching formulation preserves the feasible spectrum allocation set.
The approximation arises from the use of decoding-dependent surrogate weights and the relaxation of the actual decoding order within each BS, rather than from the spectrum allocation constraints.

\subsection{Distributed Convergence and Near-Optimality}
\label{subsec:csma-convergence}

We next analyze DCNA using the $\varepsilon$-auction framework underlying distributed CSMA-based assignment mechanisms~\cite{NaparstekLeshem2014TSP}.
For a user-slot allocation $Z$, define its approximate network utility as
\begin{equation}
F(Z)\triangleq
\sum_{u\in\mathcal{U}}
\sum_{s\in\mathcal{S}}
Z_{u,s}\bar{W}_{u,s}.
\end{equation}
Let $Z^\star$ denote an optimal solution to \eqref{eq:net-opt-Z}.

We consider auction executions in which the utility weights remain fixed, all slots are available to each user, and accepted bids are processed as sequential auction updates based on current prices.
We further assume that whenever an unassigned user exists, a successful auction update occurs in finite time with probability one.
These conditions characterize sequential auction dynamics implemented through successful CSMA contention.

\begin{proposition}[Finite-time convergence and near-optimality]
\label{prop:csma-convergence}
Under the above conditions, for any $\varepsilon>0$, DCNA reaches a feasible user-slot allocation $\hat{Z}\in\mathcal{Z}$ in finite time with probability one.
Furthermore,
\begin{equation}
0\leq F(Z^\star)-F(\hat{Z})
\leq N\varepsilon.
\label{eq:eps_gap}
\end{equation}
\end{proposition}

\begin{IEEEproof}
We first establish finite-time convergence and then derive the optimality gap.

\emph{Finite-time convergence:}
Each successful auction update increases the price of the selected slot by at least $\varepsilon$.
Moreover, once a slot becomes occupied, it remains occupied, although its assigned user may change.

Let
\begin{equation}
W_{\max}\triangleq\max_{u,s}\bar{W}_{u,s},
\qquad
W_{\min}\triangleq\min_{u,s}\bar{W}_{u,s},
\end{equation}
and define $\Delta_W=W_{\max}-W_{\min}$.

Before termination, at least one user remains unassigned and, since $|\mathcal{U}|=|\mathcal{S}|$, at least one slot remains unoccupied.
Every unoccupied slot has its initial price of zero.

Consider a successful bid by user $u$ for an occupied slot $s$.
Since an unoccupied slot distinct from $s$ is available, the second-best surplus satisfies
\begin{equation}
\pi_u^{(2)}\geq W_{\min}.
\end{equation}
The updated price therefore satisfies
\begin{align}
p'_s
&=p_s+\pi_u^{(1)}-\pi_u^{(2)}+\varepsilon\nonumber\\
&=\bar{W}_{u,s}-\pi_u^{(2)}+\varepsilon\nonumber\\
&\leq\Delta_W+\varepsilon.
\end{align}
Thus, successful bids for occupied slots increase their prices by at least $\varepsilon$ while keeping their updated prices bounded by $\Delta_W+\varepsilon$.
Consequently, only finitely many such updates can occur.
Furthermore, at most $N$ successful bids can occur for previously unoccupied slots.

Hence, the total number of successful auction updates before termination is finite.
Under the assumed finite-time successful contention condition, a feasible allocation is reached in finite time with probability one.

\emph{Near-optimality:}
Consider a user $u$ that successfully bids for slot $s$.
Immediately after the price update,
\begin{align}
\bar{W}_{u,s}-p'_s
&=\pi_u^{(1)}
-\left(\pi_u^{(1)}-\pi_u^{(2)}
+\varepsilon\right)\nonumber\\
&=\pi_u^{(2)}-\varepsilon.
\end{align}
Since the prices of all other slots remain unchanged during this update, it follows that
\begin{equation}
\bar{W}_{u,s}-p'_s
\geq
\max_{t\in\mathcal{S}}
\left\{\bar{W}_{u,t}-p'_t\right\}
-\varepsilon.
\end{equation}
Since slot prices are nondecreasing and the price of slot $s$ remains unchanged as long as user $u$ retains it, this inequality remains valid throughout its allocation to slot $s$.
If the user is displaced, it resumes bidding and the inequality is restored upon its next successful allocation.

Let $\hat{s}_u$ denote the slot assigned to user $u$ at termination, and let $s_u^\star$ denote its slot under an optimal matching.
The resulting allocation satisfies $\varepsilon$-complementary slackness, namely,
\begin{equation}
\bar{W}_{u,\hat{s}_u}-p_{\hat{s}_u}
\geq
\bar{W}_{u,s_u^\star}-p_{s_u^\star}
-\varepsilon.
\end{equation}
Summing over all users yields
\begin{align}
\sum_{u\in\mathcal{U}}\bar{W}_{u,\hat{s}_u}
-\sum_{u\in\mathcal{U}}p_{\hat{s}_u}
&\geq
\sum_{u\in\mathcal{U}}\bar{W}_{u,s_u^\star}\nonumber\\
&\quad-
\sum_{u\in\mathcal{U}}p_{s_u^\star}
-N\varepsilon.
\end{align}
Since both allocations are perfect matchings, their price sums are identical.
Canceling these terms gives
\begin{equation}
F(\hat{Z})\geq F(Z^\star)-N\varepsilon.
\end{equation}
The nonnegativity of the optimality gap follows from the optimality of $Z^\star$, completing the proof.
\end{IEEEproof}

Proposition~\ref{prop:csma-convergence} establishes that the optimality gap of DCNA relative to the centralized matching solution can be made arbitrarily small by reducing $\varepsilon$.
The result does not require the highest bidder to win each contention round, provided that successful contention implements the stated auction updates.

\begin{remark}[Centralized and distributed optimality]
\label{rem:central-vs-dist}
Corollary~\ref{cor:hungarian} and Proposition~\ref{prop:csma-convergence} characterize optimality with respect to the approximate optimization problem in \eqref{eq:net-opt-Z}.
The performance relative to the original problem in \eqref{eq:net-utility-general} additionally depends on the accuracy of the matching approximation, as analyzed next.
\end{remark}

\subsection{Performance Relative to the Original Optimization Problem}
\label{subsec:original-problem-performance}

We now combine the rate approximation bounds with the centralized and distributed optimality guarantees to characterize the performance of the proposed framework relative to the original network utility maximization problem.

Let $J(A)$ denote the actual network utility associated with a feasible spectrum allocation $A\in\mathcal{A}$, namely,
\begin{equation}
J(A)\triangleq
\sum_{u\in\mathcal{U}}
U\!\left(\mathrm{Rate}_u(A)\right),
\label{eq:true-network-utility}
\end{equation}
where $\mathrm{Rate}_u(A)$ denotes the rate metric introduced in Section~\ref{subsec:problem-formulation}, expressed as a function of the corresponding spectrum allocation matrix and evaluated according to the actual SIC decoding positions.
Let $A^\star\in\mathcal{A}$ denote an optimal solution to the original problem.

Recall that $\Phi:\mathcal{Z}\rightarrow\mathcal{A}$ maps a feasible user-slot allocation to its corresponding spectrum allocation.
We define the uniform utility approximation error as
\begin{equation}
\delta\triangleq
\max_{Z\in\mathcal{Z}}
\left|J(\Phi(Z))-F(Z)\right|.
\label{eq:uniform-utility-error}
\end{equation}
This quantity captures both the residual UL interference approximation error and the discrepancy between the assigned slots and the actual SIC decoding positions.

To obtain an explicit bound on $\delta$, suppose that $U(\cdot)$ is Lipschitz continuous with constant $L_U$ over the range of actual and approximate rates.
For each user $u$, define
\begin{equation}
\begin{split}
d_u\triangleq
\max_{\substack{b\in\mathcal{B}\\
r,\rho\in\{1,\ldots,K\}}}
\big\{
&\Delta_{u,(b,\rho)}\\
&+
|W_{u,(b,\rho)}-W_{u,(b,r)}|
\big\}.
\end{split}
\label{eq:uniform-user-rate-error}
\end{equation}
Suppose that the interference bounds in Lemma~\ref{lem:surrogate-fidelity} hold uniformly over all feasible spectrum allocations and contain the corresponding interference approximations.
For the UL and DL sum-rate metric, it follows from \eqref{eq:total-rate-error} that
\begin{equation}
\left|
\mathrm{Rate}_u(\Phi(Z))
-\widetilde{\mathrm{Rate}}_u(Z)
\right|
\leq d_u,
\qquad \forall Z\in\mathcal{Z}.
\end{equation}
By Lipschitz continuity and the triangle inequality,
\begin{align}
&|J(\Phi(Z))-F(Z)|\nonumber\\
&\quad\leq
\sum_{u\in\mathcal{U}}
\left|
U\!\left(\mathrm{Rate}_u(\Phi(Z))\right)
-
U\!\left(\widetilde{\mathrm{Rate}}_u(Z)\right)
\right|
\nonumber\\
&\quad\leq L_U\sum_{u\in\mathcal{U}}d_u.
\end{align}
Consequently,
\begin{equation}
\delta\leq L_U\sum_{u\in\mathcal{U}}d_u.
\label{eq:uniform-error-bound}
\end{equation}
In particular, for the sum-rate maximization objective, $U(x)=x$ and $L_U=1$.

\begin{theorem}[Performance relative to the original problem]
\label{thm:original-problem-gap}
Let $Z^\star$ denote the optimal centralized matching solution and let $\hat{Z}$ denote the allocation obtained by DCNA under the conditions of Proposition~\ref{prop:csma-convergence}.
For the uniform utility approximation error $\delta$ defined in \eqref{eq:uniform-utility-error}, the following bounds hold:
\begin{align}
0\leq J(A^\star)-J(\Phi(Z^\star))
&\leq 2\delta,
\label{eq:central-original-gap}\\
0\leq J(A^\star)-J(\Phi(\hat{Z}))
&\leq 2\delta+N\varepsilon.
\label{eq:distributed-original-gap}
\end{align}
\end{theorem}

\begin{IEEEproof}
By Theorem~\ref{thm:role-aware-reduction}, there exists a feasible user-slot allocation $Z^\dagger\in\mathcal{Z}$ such that $\Phi(Z^\dagger)=A^\star$.
By the definition of $\delta$ and the optimality of $Z^\star$,
\begin{equation}
J(A^\star)
\leq F(Z^\dagger)+\delta
\leq F(Z^\star)+\delta.
\end{equation}
Applying \eqref{eq:uniform-utility-error} once again yields
\begin{equation}
J(A^\star)
\leq J(\Phi(Z^\star))+2\delta,
\end{equation}
establishing \eqref{eq:central-original-gap}.

For the distributed solution, Proposition~\ref{prop:csma-convergence} establishes that
$F(Z^\star)\leq F(\hat{Z})+N\varepsilon$.
Combining this inequality with the preceding bounds gives
\begin{align}
J(A^\star)
&\leq F(Z^\star)+\delta\nonumber\\
&\leq F(\hat{Z})+N\varepsilon+\delta\nonumber\\
&\leq J(\Phi(\hat{Z}))+2\delta+N\varepsilon,
\end{align}
establishing \eqref{eq:distributed-original-gap}.
The nonnegativity of both optimality gaps follows from the feasibility of the corresponding spectrum allocations and the optimality of $A^\star$.
\end{IEEEproof}

Under the conditions of \eqref{eq:uniform-error-bound}, Theorem~\ref{thm:original-problem-gap} further yields
\begin{equation}
J(A^\star)-J(\Phi(\hat{Z}))
\leq
2L_U\sum_{u\in\mathcal{U}}d_u
+N\varepsilon.
\label{eq:overall-performance-bound}
\end{equation}

The bound in \eqref{eq:overall-performance-bound} explicitly separates the two sources of performance loss.
The first term captures the accuracy of the matching-based approximation, while the second term captures the additional optimality loss introduced by the distributed auction.
The latter can be made arbitrarily small by reducing $\varepsilon$, whereas reducing the former requires more accurate interference approximations and better correspondence between the assigned slots and the actual SIC decoding positions.

In particular, if $d_u\leq d$ for all $u\in\mathcal{U}$, then the average utility gap satisfies
\begin{equation}
\frac{J(A^\star)-J(\Phi(\hat{Z}))}{N}
\leq 2L_Ud+\varepsilon.
\label{eq:normalized-performance-gap}
\end{equation}
Thus, provided that $d$ and $L_U$ remain uniformly bounded independently of $N$, the average utility gap admits a network-size-independent upper bound.

\subsection{Computational and Signaling Complexity}
\label{subsec:complexity-overhead}

\paragraph*{Centralized Solution}
Constructing the utility weight matrix requires evaluating $N^2$ user-slot weights.
With precomputed interference summaries and DL power sums, this requires $\mathcal{O}(N^2)$ operations, assuming constant-time utility evaluation.
The Hungarian algorithm subsequently solves the assignment problem in $\mathcal{O}(N^3)$ time.
Thus, the overall centralized computational complexity is $\mathcal{O}(N^3)$, excluding the collection and preprocessing of channel statistics.

\paragraph*{Distributed Solution}
DCNA distributes the computation of the utility weights across users and maintains $K$ slot prices at each BS.
Each user requires $\mathcal{O}(|\mathcal{S}_u|)$ operations to evaluate its surpluses and determine its best and second-best slots per contention attempt.
Each BS performs local price and allocation updates and periodically broadcasts $\mathcal{O}(K)$ scalars.
Additional control signaling consists of short allocation requests, acknowledgments, and allocation notifications.

Under the conditions of Proposition~\ref{prop:csma-convergence}, each slot can receive at most one successful bid while unoccupied and at most
$\lfloor(\Delta_W+\varepsilon)/\varepsilon\rfloor$
subsequent successful bids while occupied.
Consequently, the total number of successful auction updates is bounded by
\begin{equation}
T_{\mathrm{succ}}
\leq
N\left(
1+
\left\lfloor
\frac{\Delta_W+\varepsilon}{\varepsilon}
\right\rfloor
\right).
\end{equation}
Hence, the number of successful updates is
$\mathcal{O}(N(1+\Delta_W/\varepsilon))$.
For fixed $\varepsilon$ and uniformly bounded utility weights, this bound scales linearly with $N$.
The total number of contention attempts and the corresponding convergence time additionally depend on the CSMA contention dynamics.

In practice, the per-user computational burden can be further reduced by restricting $\mathcal{S}_u$ to slots associated with a subset of promising BSs, similarly to the truncated auction variants in~\cite{NaparstekLeshem2014TSP}.
Such restrictions reduce the number of evaluated weights, but may affect feasibility, convergence, and optimality.
The guarantees established above concern the unrestricted assignment problem.

\paragraph*{Exhaustive Search}
The number of feasible spectrum allocations in the original problem is
\begin{equation}
|\mathcal{A}|
=
\binom{N}{K}
\binom{N-K}{K}
\cdots
\binom{K}{K}
=
\frac{N!}{(K!)^X}.
\end{equation}
Exhaustive search over these allocations becomes prohibitive as the network size increases.
In contrast, the proposed matching approximation admits a polynomial-time centralized solution and a distributed realization based on local computations and limited control signaling.

\section{Numerical Results}

In this section, we evaluate the performance of the proposed spectrum allocation framework through numerical simulations.
We first consider small-scale networks, where exhaustive search (ES) is computationally feasible, to assess the accuracy of the matching-based approximation relative to the globally optimal spectrum allocation.
We then consider large-scale networks to evaluate the performance of DCNA relative to its centralized counterpart, CNMM, and other baseline methods.
Of particular interest is the ability of DCNA to preserve the performance of the centralized solution while relying on local computations and limited control signaling.

\subsection{Simulation Setup and Evaluation Metrics}

We consider the hybrid NOMA--OMA network architecture described in Section~II under the full-load regime $N=KX$, where each BS serves exactly $K$ users in both UL and DL.
The BSs and users are independently and uniformly distributed over a square area of size $5~\mathrm{km}\times5~\mathrm{km}$.
The wireless channels are modeled using distance-dependent path loss with exponent $\eta$ and Rayleigh small-scale fading.
The noise power is given by $\sigma^2=N_0B$, where $B$ denotes the channel bandwidth.
Consistent with the considered network model, different BSs operate over orthogonal channels, and thus inter-cell interference is not considered.
The main simulation parameters are summarized in Table~\ref{tab:simulation_parameters}.

\begin{table}[!t]
\centering
\caption{Simulation parameters}
\label{tab:simulation_parameters}
\normalsize
\renewcommand{\arraystretch}{1.15}
\begin{tabular}{ll}
\toprule
Parameter & Value \\
\midrule
Area size & $5~\mathrm{km}\times5~\mathrm{km}$ \\
Users per BS & $K\in\{2,3,4\}$ \\
Full load & $N=KX$ \\
Path-loss exponent & $\eta=4$ \\
Channel bandwidth & $B=10~\mathrm{MHz}$ \\
UL transmit power & $P^{\UL}=23~\mathrm{dBm}$ \\
DL transmit power & $P^{\DL}_b=30~\mathrm{dBm}$ \\
Fading realizations & $N_{\mathrm{mc}}=1500$ \\
\bottomrule
\end{tabular}
\end{table}

To focus on the impact of spectrum allocation, all schemes are evaluated using the same physical-layer model and power parameters.
We consider the sum-rate maximization objective, corresponding to $U(x)=x$ and a rate metric given by the sum of the UL and DL rates.
The main performance metric is the average UL and DL sum-rate per user, given by
\begin{equation}
R_{\mathrm{avg}}
=
\frac{B}{N}
\sum_{u\in\mathcal{U}}
\left(
R^{\UL}_u+R^{\DL}_u
\right),
\label{eq:average_user_rate}
\end{equation}
where $R^{\UL}_u$ and $R^{\DL}_u$ denote the UL and DL rates in bits/s/Hz, respectively.
The resulting average user rate is reported in Mbps.

We consider the following spectrum allocation schemes: (i) \textbf{ES:}
    An exhaustive-search benchmark that evaluates all feasible spectrum allocations to obtain the globally optimal solution to \eqref{eq:net-utility-general}.
    Due to its combinatorial complexity, ES is considered only in small-scale networks. (ii) \textbf{CNMM:}
    The centralized NOMA maximum matching algorithm, which obtains the optimal solution to the matching-based approximation in \eqref{eq:net-opt-Z} using the Hungarian algorithm. (iii) \textbf{DCNA:} The proposed distributed CSMA-based NOMA auction algorithm, which solves the matching-based approximation through local utility computations, distributed price updates, and CSMA-based contention. (iv) \textbf{PCSUM:} The power-controlled system-wide utility maximization algorithm \cite{Pirnia_IET_2023}, which employs coalition formation and simulated annealing for joint user association and power control, adapted to our system constraints. (v) \textbf{Random:}
    A randomly generated feasible spectrum allocation satisfying the full-load constraints in \eqref{eq:capacity-generalK}.

The comparison with ES enables us to assess the performance loss introduced by the matching-based approximation, whereas the comparison between DCNA and CNMM enables us to evaluate the performance of the distributed implementation.
The comparisons with PCSUM and random allocation further characterize the performance gains achieved by the proposed framework.

\subsection{Small-Scale Performance Evaluation}
\label{subsec:results_es_small}

We first evaluate the proposed framework in small-scale networks, where the globally optimal spectrum allocation can be obtained through ES. This comparison complements the theoretical performance bounds established in Section~\ref{sec:theory} by quantifying the empirical performance gap relative to the original optimization problem.

\begin{figure}[ht]
\centering

\subfloat[$K=2$]{%
  \includegraphics[width=0.95\columnwidth]{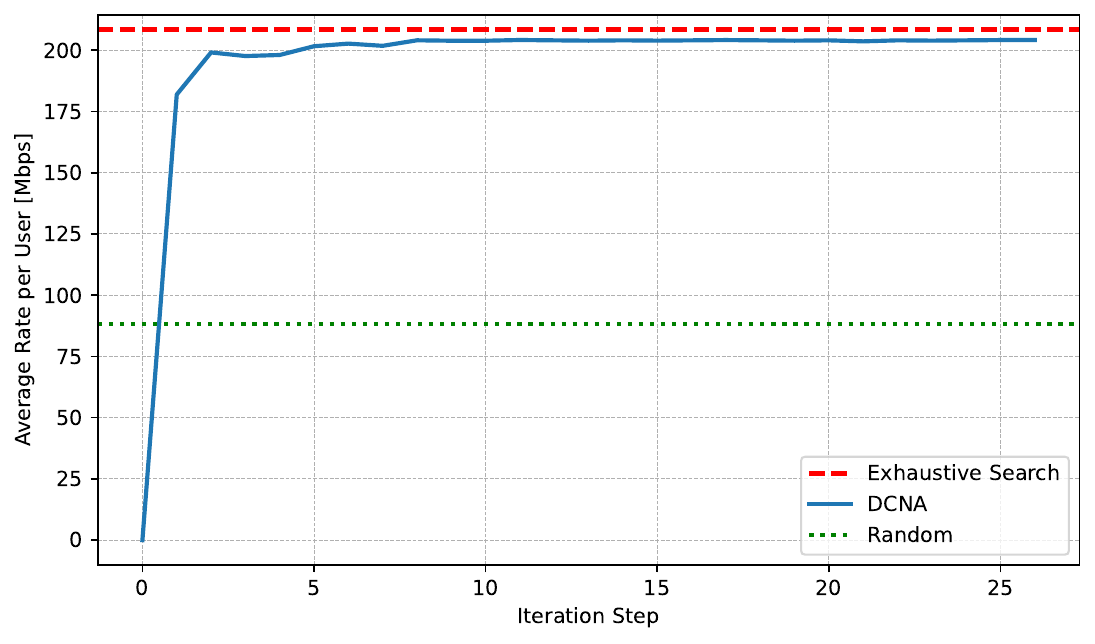}%
  \label{fig:es_col_a}}
\par\vspace{0.8mm}

\subfloat[$K=3$]{%
  \includegraphics[width=0.95\columnwidth]{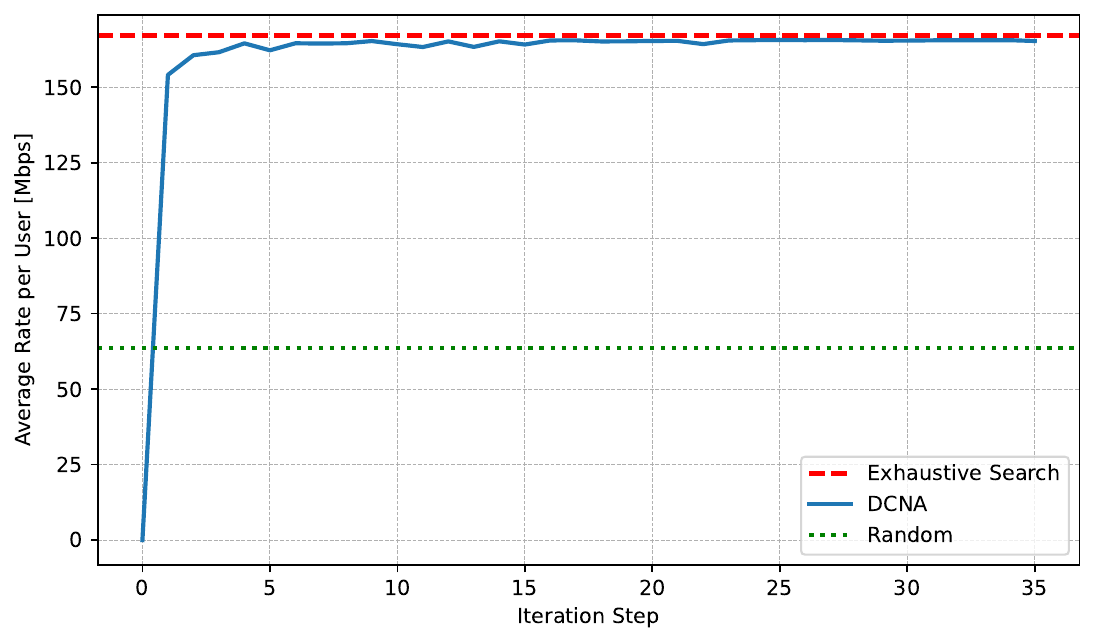}%
  \label{fig:es_col_b}}
\par\vspace{0.8mm}

\subfloat[$K=4$]{%
  \includegraphics[width=0.95\columnwidth]{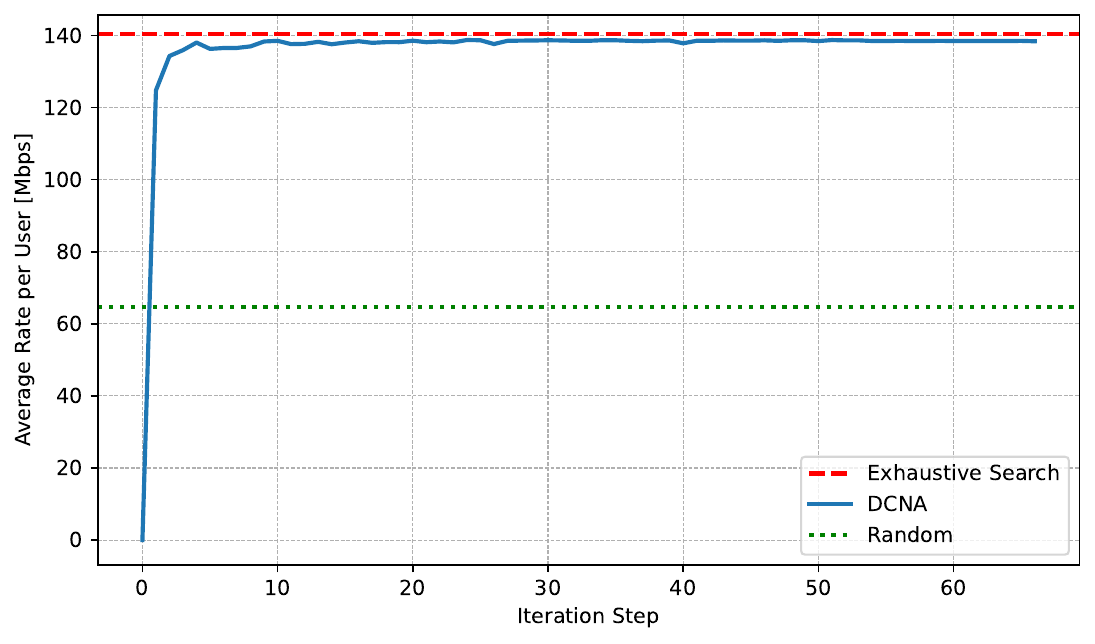}%
  \label{fig:es_col_c}}

\caption{Convergence of DCNA in representative small-scale network realizations for different NOMA group sizes.}
\label{fig:es_validation_col}
\end{figure}

Fig.~\ref{fig:es_validation_col} illustrates the evolution of the average user rate achieved by DCNA over the algorithm iterations for representative network realizations with $K=2$, $3$, and $4$.
The globally optimal performance obtained through ES is shown as a horizontal dashed line, providing an upper bound on the performance of any feasible spectrum allocation.

For all three considered group sizes, DCNA rapidly improves the spectrum allocation and approaches the globally optimal performance.
In the illustrated realizations, the final performance of DCNA is essentially indistinguishable from that of ES.
Furthermore, DCNA achieves substantially higher rates than random allocation, demonstrating the importance of accounting for the interdependence among users sharing spectral resources.

These results illustrate the ability of the distributed auction mechanism to achieve efficient spectrum allocation through local interactions among users and BSs, without requiring centralized optimization.

\begin{table}[t]
\centering
\caption{Average user rate (Mbps) in small-scale networks}
\label{tab:es_results}
\normalsize
\renewcommand{\arraystretch}{1.15}
\begin{tabular}{c|c|c|c|c}
\hline
$K$ & ES & \makecell{CNMM \\ (centralized)} &
\makecell{\textbf{DCNA} \\ \textbf{(proposed)}} & Random \\
\hline
2 & 208 & 204 & \textbf{204} & 88 \\
3 & 167 & 165 & \textbf{165} & 63 \\
4 & 140 & 138 & \textbf{138} & 65 \\
\hline
\end{tabular}
\end{table}

Table~\ref{tab:es_results} complements the convergence results by reporting the average performance over $25$ independent simulation realizations.
For all considered values of $K$, DCNA and CNMM achieve identical average user rates at the reported numerical precision.
Moreover, their performance remains very close to the globally optimal performance obtained through ES.

Specifically, DCNA achieves approximately $98.1\%$, $98.8\%$, and $98.6\%$ of the globally optimal average user rate for $K=2$, $3$, and $4$, respectively.
Thus, despite the approximations introduced to obtain the tractable matching formulation, the resulting spectrum allocations exhibit a performance loss of less than $2\%$ relative to the ES benchmark in the considered scenarios.

These results provide two important observations.
First, the proposed matching-based approximation effectively captures the interdependence among NOMA users, yielding near-optimal spectrum allocations in the considered small-scale networks.
Second, DCNA preserves the performance of the centralized matching solution while avoiding centralized collection and processing of global channel information.

The latter observation is particularly important for large-scale networks, where centralized spectrum allocation becomes increasingly demanding in terms of computational and communication resources.

\subsection{Large-Scale Performance Evaluation}
\label{subsec:results_large_scale}

We next evaluate the proposed framework in large-scale networks, where exhaustive search is computationally prohibitive.
To maintain a consistent total number of users across different NOMA group sizes, we fix $N=600$.
Accordingly, under the full-load constraint $N=KX$, the number of BSs is set to $X=300$, $200$, and $150$ for $K=2$, $3$, and $4$, respectively.

\begin{figure}[ht]
    \centering
    \includegraphics[width=\linewidth]{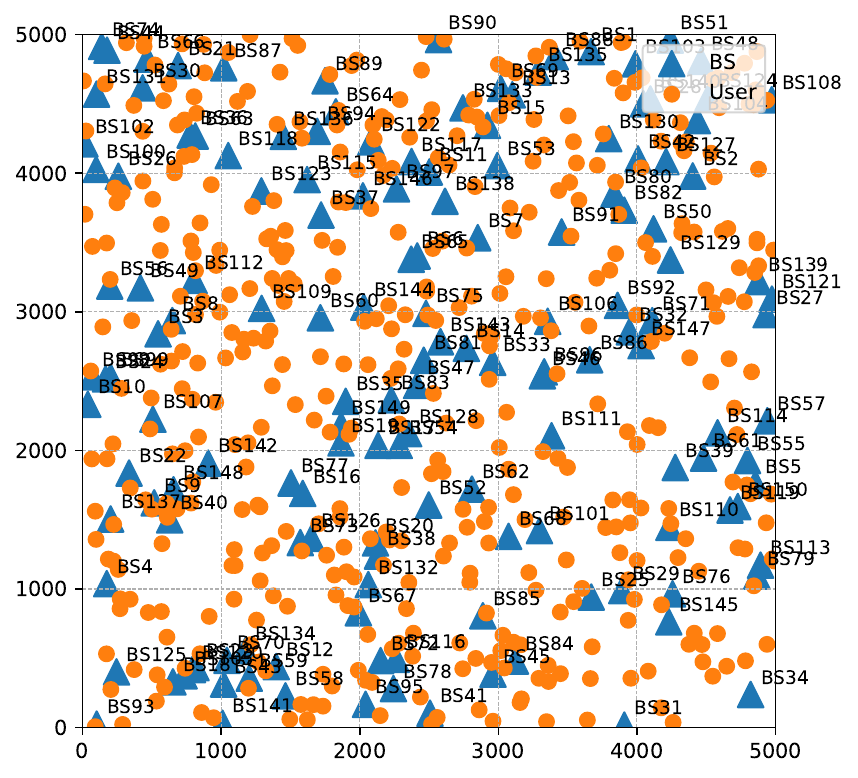}
    \caption{An illustration of a large-scale network realization.}
    \label{fig:topology_example_k3}
\end{figure}

Fig.~\ref{fig:topology_example_k3} illustrates a representative large-scale network realization.
In such networks, the large number of possible spectrum allocations makes direct combinatorial optimization impractical, motivating the development of tractable and distributed spectrum allocation mechanisms.

We compare DCNA with the centralized CNMM solution, the adapted PCSUM method~\cite{7878674}, and random feasible allocation.
All methods are evaluated using the same channel model and physical-layer parameters described in the simulation setup.
The reported results are averaged over $25$ independent simulation realizations.

\begin{table}[t]
\centering
\caption{Average user rate (Mbps) in large-scale networks with $N=600$}
\label{tab:large_scale_results}
\normalsize
\renewcommand{\arraystretch}{1.15}
\begin{tabular}{l|c|c|c}
\hline
& $K=2$ & $K=3$ & $K=4$ \\
Algorithm & $X=300$ & $X=200$ & $X=150$ \\
\hline
CNMM (centralized) & 168 & 114 & 85 \\
\textbf{DCNA (proposed)} & \textbf{168} & \textbf{114} & \textbf{85} \\
PCSUM~\cite{Pirnia_IET_2023} & 114 & 84 & 65 \\
Random & 18 & 14 & 13 \\
\hline
\end{tabular}
\end{table}

Table~\ref{tab:large_scale_results} presents the performance results for the three considered NOMA group sizes.
As observed in the small-scale networks, DCNA achieves the same average user rate as CNMM at the reported numerical precision.
This demonstrates that the distributed auction mechanism maintains the performance of the centralized matching solution also in networks with hundreds of users and BSs.

Furthermore, DCNA consistently outperforms the adapted PCSUM method and random allocation.
Specifically, compared with PCSUM, DCNA improves the average user rate by approximately $47.4\%$, $35.7\%$, and $30.8\%$ for $K=2$, $3$, and $4$, respectively.
These substantial performance gains demonstrate the effectiveness of the proposed matching-based spectrum allocation framework across different network configurations.

The performance gains relative to random allocation are even more pronounced.
DCNA achieves average user rates approximately $9.3$, $8.1$, and $6.5$ times those obtained through random allocation for $K=2$, $3$, and $4$, respectively.
These results further highlight the importance of carefully determining the composition of NOMA groups rather than assigning users to spectral resources without accounting for their channel conditions and decoding-dependent rates.

We also observe that the average user rate decreases as $K$ increases in the considered network configurations.
This behavior reflects the combined effects of increasing the number of users sharing each channel and decreasing the number of available BSs under the fixed-user full-load regime.
Nevertheless, the performance advantage of DCNA over the considered baseline methods remains substantial across all three configurations.

Overall, the numerical results demonstrate the effectiveness of the proposed approach in both small-scale and large-scale NOMA networks.
The matching-based approximation yields near-optimal performance in the small-scale scenarios, while the distributed auction mechanism consistently preserves the performance of its centralized counterpart.
In large-scale networks, DCNA achieves substantial performance gains over the considered baseline methods while relying on local computations and distributed control signaling.
These properties make the proposed approach particularly attractive for spectrum allocation in large-scale NOMA networks.

\section{Conclusion}

We studied distributed multi-user spectrum allocation in large-scale NOMA networks, jointly accounting for UL and DL communications.
To address the interdependence among users sharing spectral resources, we developed a novel matching-based optimization framework that captures decoding-dependent rates using locally available channel statistics.
The resulting maximum-weight perfect matching formulation enables an efficient centralized solution and a distributed CSMA-based NOMA auction (DCNA) algorithm operating through local computations and limited control signaling.

We established rate approximation bounds and, under the stated auction conditions, proved finite-time convergence of DCNA with probability one and an arbitrarily small optimality gap relative to the centralized matching solution.
Furthermore, we established performance bounds relative to the original optimization problem, accounting for both the matching approximation and the distributed auction.

Numerical results demonstrated that DCNA achieves more than $98\%$ of the globally optimal performance in the considered small-scale networks.
In large-scale networks, DCNA achieves essentially the same performance as its centralized counterpart while improving the average user rate by approximately $31$--$47\%$ compared with the adapted PCSUM method.

Future research directions include extending the framework to networks with inter-cell interference, heterogeneous QoS requirements, time-varying traffic, user mobility, imperfect channel information, and SIC error propagation.
Integrating learning-based mechanisms to improve spectrum allocation in dynamic environments while maintaining theoretical performance guarantees is another promising direction.

\bibliographystyle{IEEEtran}
\bibliography{ref}

\end{document}